\documentclass{appolb}
\usepackage{amsmath}
\usepackage{graphicx}
\makeatletter\renewcommand\Out@received{}\makeatother
\headtitle{QCD at low energies: Dyson--Schwinger technique}
\headauthor{M. Frasca}
\begin{document}
\title{QCD at low energies: Dyson--Schwinger technique%
\thanks{Presented at XVII QCHS, Wroc\l aw, Poland, 29 June--4 July 2026.}}
\author{Marco Frasca\address{Rome, Italy}}
\maketitle
\begin{abstract}
We discuss how the infrared gluon propagator determines the interaction between quarks. We address this question using the differential form of the Dyson--Schwinger equations. In a class of Yang--Mills solutions, nonlinear scalar waves lead to a discrete pole expansion for the transverse propagator. We compare scalar glueball masses and the running of the coupling with lattice results. At quadratic order in the color current, the propagator fixes the form factor of a nonlocal Nambu--Jona-Lasinio interaction. Its lightest pole accounts for about $96\%$ of the zero-momentum kernel when the mass shift is neglected.
\end{abstract}

\section{Strong coupling and nonlinear waves}
At low energies, the momentum dependence of the gluon propagator determines how well a contact interaction can approximate gluon exchange. To calculate this dependence we use the differential formulation of the Dyson--Schwinger hierarchy due to Bender, Milton and Savage~\cite{BMS}. We first illustrate the method in a massless scalar theory. With $\Box=\partial_t^2-\nabla^2$, the classical field obeys
\begin{equation}
 \Box\phi+\lambda\phi^3=j.
 \label{classical}
\end{equation}
With $z=\sqrt{\lambda}\,x$, the source enters as $j(z/\sqrt{\lambda})/\lambda$. The formal expansion $\phi=\sum_{n\geq0}\lambda^{-n}\phi_n$ then starts with $\Box_z\phi_0+\phi_0^3=0$. Each successive term satisfies a linear equation with the same operator $\Box_z+3\phi_0^2$. In the original coordinates a family of exact solutions is
\begin{equation}
 \phi_0(x)=\mu\left(\frac{2}{\lambda}\right)^{1/4}
 \operatorname{sn}(p\cdot x+\theta,i),\qquad
 p^2=\mu^2\sqrt{\lambda/2},
 \label{wave}
\end{equation}
where $\mu$ and $\theta$ fix the amplitude and phase. The Jacobi function has modulus $i$. The dispersion relation follows from $\operatorname{sn}''(u,i)=-2\operatorname{sn}^3(u,i)$.

The first variation $G(x,y)=\delta\phi(x)/\delta j(y)|_{j=0}$ satisfies
\begin{equation}
 [\Box_x+3\lambda\phi_0^2(x)]G(x,y)=\delta^{(4)}(x-y).
\end{equation}
Differentiating Eq.~(\ref{wave}) with respect to $\theta$ gives a homogeneous solution proportional to $\operatorname{cn}(u,i)\operatorname{dn}(u,i)$, with $u=p\cdot x+\theta$. Its odd Fourier harmonics give the poles of the translation-invariant kernel constructed in Refs.~\cite{FG,YM},
\begin{equation}
 \Delta(p)=\sum_{n=0}^{\infty}\frac{B_n}{p^2-m_n^2+i\epsilon},\quad
 m_n=(2n+1)\frac{\pi}{2K(i)}\mu(\lambda/2)^{1/4},
 \label{poles}
\end{equation}
\begin{equation}
 B_n=\frac{\pi^3}{4K^3(i)}(2n+1)^2
 \frac{e^{-(n+1/2)\pi}}{1+e^{-(2n+1)\pi}}.
 \label{weights}
\end{equation}
Here $K$ is the complete elliptic integral of the first kind. The phase prescription in this construction matters because the background in the response equation depends explicitly on $x$.

\section{Differential Dyson--Schwinger equations}
For $Z[j]=\int[d\phi]\exp\{iS+i\int j\phi\}$, the connected functions are $G_n=i^{-n}\delta^n\ln Z/\delta j^n$ at $j=0$. Averaging Eq.~(\ref{classical}) and decomposing $\langle\phi^3\rangle$ into connected functions gives
\begin{equation}
 \Box G_1+\lambda G_1^3+3\lambda G_2(x,x)G_1
       +\lambda G_3(x,x,x)=0.
 \label{ds}
\end{equation}
The term linear in $G_1$ defines $\delta m^2=3\lambda G_2(x,x)$ after regularization and renormalization. Differentiating the source-dependent equation before setting $j=0$ introduces $G_3(x,x,y)$ and $G_4(x,x,x,y)$. In the solution of Ref.~\cite{YM}, these terms and $G_3(x,x,x)$ vanish. This closes the first two equations without requiring higher correlators to vanish at separated points. Reference~\cite{discrete} discusses the Gaussian continuum limit of the discrete scalar theory for $d\geq4$.

In pure SU($N$) Yang--Mills theory, the ansatz $A_\mu^a=\eta_\mu^a\phi$ reduces the classical equations to Eq.~(\ref{classical}) for suitable constant tensors $\eta_\mu^a$ and $\lambda=Ng^2$~\cite{YM}. In Landau gauge we write the reduced equations for the one-point amplitude $\phi$ and the scalar response $R$ as
\begin{equation}
 \begin{split}
 [\Box+\delta m^2]\phi+Ng^2\phi^3&=0,\\
 [\Box_x+\delta m^2+3Ng^2\phi^2(x)]R(x,y)
     &=\delta^{(4)}(x-y),
 \end{split}
 \label{YMds}
\end{equation}
where $D_F=-iR$ is the time-ordered scalar part of the propagator with Feynman boundary conditions. Color contractions give the gap equation $\delta m^2=2Ng^2 D_F(x,x)$, with the coincidence limit renormalized. Neglecting this shift gives $D_F(p)=i\Delta(p)$ with $\lambda=Ng^2$ in Eqs.~(\ref{poles}) and~(\ref{weights}).

\section{Comparison with lattice results}
We fit $Z\Delta_E(p^2)$ from Eqs.~(\ref{poles}) and~(\ref{weights}) to 28 SU(2) points digitized from Fig.~4 of Ref.~\cite{Boito} ($128^4$, $\beta=2.2$, $0<p<0.5$~GeV). With $\delta m^2=0$, we obtain $m_0=0.990$~GeV and $Z=5.20$. Adding $0.4\%$ in quadrature for digitization gives a diagonal $\chi^2/{\rm dof}=32.7/26$. A single pole fits equally well ($32.5/26$), so this range does not resolve the higher poles.

Table~\ref{tab:glueball} compares our estimates for the scalar glueball with continuum extrapolations~\cite{lattice}. The largest relative deviation occurs at $N=6$, where our estimate exceeds the lattice value by $8.6\%$. For $N=4$, the estimate agrees more closely with the anisotropic result. A related gap-equation calculation appears in Ref.~\cite{particles}.
\begin{table}[htb]
\caption{Lightest $0^{++}$ mass in units of the square root of the string tension $\sigma$. The lattice values are from Table~14 of Ref.~\cite{lattice}. For SU(4) the anisotropic result is $3.56(11)$.}
\label{tab:glueball}
\centering
\begin{tabular}{c|ccccc}
\hline
$N$ & 2 & 3 & 4 & 6 & 8\\
\hline
Lattice & 3.78(7) & 3.55(7) & 3.36(6) & 3.25(9) & 3.55(12)\\
Estimate & 3.766 & 3.601 & 3.559 & 3.528 & 3.514\\
\hline
\end{tabular}
\end{table}

\begin{figure}[htb]
\centering
\includegraphics[width=.492\textwidth]{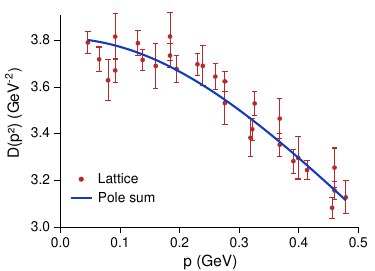}\hfill
\includegraphics[width=.492\textwidth]{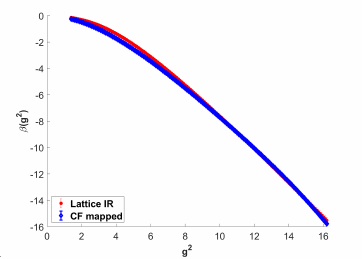}
\caption{Left, the SU(2) gluon propagator~\cite{Boito} and the infrared fit. Right, the SU(3) lattice $\beta(g^2)$~\cite{GF} and the CF curve~\cite{CF} after gradient-flow matching.}
\label{fig:beta}
\end{figure}

The right panel of Fig.~\ref{fig:beta} compares the Chaichian--Frasca (CF) $\beta$ function~\cite{CF} with the SU(3) lattice determination~\cite{GF}. We fit the change of scheme $\alpha_{\rm th}=f(\alpha_{\rm GF})=\alpha_{\rm GF}+c_1\alpha_{\rm GF}^2+c_2\alpha_{\rm GF}^3$. For $\alpha=g^2/(4\pi)$ and a common scale convention, the chain rule gives $\beta_{\rm GF}(\alpha)=\beta_{\rm th}(f(\alpha))/f'(\alpha)$.

\section{From gluon exchange to a four-quark interaction}
Integrating out the gauge field to second order in the quark color current gives the Euclidean interaction~\cite{NJL}
\begin{equation}
 S_{\rm int}=\frac{g^2}{2}\int d^4x\,d^4y\,
 J_\mu^a(x)D_{\mu\nu}^{ab}(x-y)J_\nu^b(y),\qquad
 J_\mu^a=\sum_f\bar q_f\gamma_\mu T^a q_f,
 \label{njl}
\end{equation}
where $T^a$ are the fundamental generators. In Landau gauge,
\[
 D_{\mu\nu}^{ab}(Q)=\delta^{ab}\left(\delta_{\mu\nu}-\frac{Q_\mu Q_\nu}{Q^2}\right)
 \Delta_E(Q^2),\qquad \Delta_E(Q^2)=\sum_n\frac{B_n}{Q^2+m_n^2}.
\]
A Fierz rearrangement yields a nonlocal Nambu--Jona-Lasinio interaction. The momentum dependence of the kernel also enters the quark gap equation and affects the pole structure of the quark propagator~\cite{confinement}.

For $Q^2\ll m_0^2$, the scalar form factor admits the expansion
\begin{equation}
 \Delta_E(Q^2)=C-Q^2\sum_{n=0}^\infty\frac{B_n}{m_n^4}+O(Q^4),
 \qquad C=\sum_{n=0}^\infty\frac{B_n}{m_n^2}.
\end{equation}
The contact term gives a coupling proportional to $g^2C$ in each channel, up to color and Fierz factors. Equations~(\ref{poles}) and~(\ref{weights}) yield $m_0^2C=0.7178$ and $B_0=0.6855$ when $\delta m^2=0$. Thus the lightest pole alone supplies $95.5\%$ of the contact term. The next term quantifies the leading correction as the momentum transfer increases.

\end{document}